\documentclass[fleqn,usenatbib]{mnras}

\usepackage{newtxtext,newtxmath}
\usepackage[T1]{fontenc}

\DeclareRobustCommand{\VAN}[3]{#2}
\let\VANthebibliography\thebibliography
\def\thebibliography{\DeclareRobustCommand{\VAN}[3]{##3}\VANthebibliography}

\usepackage{graphicx}
\usepackage{amsmath}

\def\msun{M$_{\odot}$}

\def\jm{$j$--$M$}
\def\jmstar{$j_\star$--$M_\star$}

\title[SIMBA angular-momentum evolution]{Angular momentum across the baryonic and dark matter components of SIMBA galaxies from $z=0$ to $z=2$}

\author[E. Elson]{
E. Elson,$^{1}$\thanks{E-mail: eelson@uwc.ac.za (EE)}
\\
$^{1}$Department of Physics \& Astronomy, University of the Western Cape, Bellville 7535, South Africa\\
}

\date{Accepted XXX. Received YYY, in original form ZZZ}
\pubyear{\the\year{}}

\begin{document}
\label{firstpage}
\pagerange{\pageref{firstpage}--\pageref{lastpage}}
\maketitle

\begin{abstract}
The SIMBA cosmological hydrodynamical simulation is used to investigate the specific angular-momentum--mass relations of the stellar, total-gas, H\,{\sc i}, and dark matter components of galaxies and haloes from $z=0$ to $z=2$. Particle-based angular momenta are measured within component-dependent apertures, and the analysis is restricted to well-centred systems for which the centre-of-mass and peak-density positions are closely aligned. {Both gas measurements use the dense gas elements assigned to galaxies, leading to the H\,{\sc i} selected for this study tracing a denser subset of the atomic gas than is typically measured in 21-cm emission.} {At $z=0$, the resulting H\,{\sc i} relation has a slope of $\alpha=0.512$, close to the stellar slope of 0.532, while the total-gas relation is steeper ($\alpha=0.880$) and the dark matter slope is 0.662.} The stellar relation is already established by $z=2$ and becomes progressively steeper and tighter towards the present day. {The total-gas and H\,{\sc i} relations for the selected gas change most strongly between $z=0.5$ and $z=0$.} Residuals about the stellar and total-gas relations show little correspondence at $z=0$ and $z=0.5$, become correlated at $z=1$, and are strongly correlated at $z=2$, while stellar--dark matter residual correlations remain weak throughout. {Partial Spearman tests controlling for stellar mass show little persistent association between $j_\star$ and the H\,{\sc i} or total-gas fractions measured from these particles.} By contrast, $j_\star$ anticorrelates strongly with stellar bulge-to-total ratio at every epoch, with the partial rank coefficient strengthening from $-0.371$ at $z=0$ to $-0.728$ at $z=2$. These results show that the angular-momentum distributions of the different mass components do not evolve in parallel, and that stellar structure is more closely associated with $j_\star$ at fixed stellar mass than gas fraction is.
\end{abstract}


\section{Introduction}
\label{sec:introduction}

Angular momentum is a fundamental quantity in galaxy formation and evolution, linking the acquisition of cosmological torques to the sizes, kinematics, morphologies, and internal structures of galaxies. A particularly useful empirical description is the relation between specific angular momentum and mass. For stellar discs and nearby galaxy samples, the \jmstar\ relation is well described by a power law, with its location and scatter depending on morphology and other structural properties \citep[e.g.][]{obreschkow2014,cortese2016,posti_2018b}. Large H\,{\sc i}-selected samples have similarly shown that galaxies with different gas contents and stellar structures occupy systematically different regions of the \jmstar\ plane \citep{mancerapina2021,hardwick2022,elson_2023,elson_2024a}. These relations therefore provide a compact way of connecting the angular-momentum content of galaxies to their broader baryonic state.
{Observations of nearby galaxies have also established a baryonic specific angular momentum--mass relation by combining the stellar and atomic gas contributions \citep{elson2017,kurapati2018,mancerapina2021a,mancerapina2021}. For molecular gas, \citet{geesink2025} found $j_{\mathrm{H}_2}\propto M_{\mathrm{H}_2}^{0.53}$ in 51 nearby disc galaxies from PHANGS--ALMA.}

The different mass components of a galaxy need not, however, acquire or retain angular momentum in the same way. Stars preserve an integrated record of past star formation and dynamical evolution, while cold gas remains susceptible to continuing accretion, feedback, recycling, and phase changes. Dark matter responds to the assembly of the halo and provides the gravitational environment within which the baryonic components evolve. Hydrodynamical simulations consequently provide an important means of comparing the angular momentum of stars, gas, and dark matter on a galaxy-by-galaxy basis. Studies using EAGLE and Illustris have shown that baryonic angular momentum can depend on gas accretion, feedback, morphology, mergers, and the assembly history of the host halo \citep{zavala2016,lagos2017,zjupa2017}. The extent to which the angular-momentum excess or deficit of one component is mirrored by another is therefore a useful diagnostic of how tightly their evolutionary histories remain coupled.

The redshift evolution of these relations provides an additional constraint. Observational studies have found a well-defined \jmstar\ relation out to $z\gtrsim1$, although the amount of inferred evolution depends on sample selection and methodology \citep{swinbank2017,tiley2021}.
{At $z\sim1$, \citet{marasco2019} found little evidence for evolution in regularly rotating discs, while \citet{mancerapina2026} found a lower normalisation at $z=0.9$ than for nearby discs. At $z\sim2$, shallow slopes have been reported for star-forming galaxies \citep{alcorn2018,espejosalcedo2025}.}
Semi-analytic and hydrodynamical models likewise predict that a stellar angular-momentum--mass relation is already established at high redshift, while its subsequent evolution depends on galaxy type, gas content, and morphology \citep{lagos2017,zoldan2019}. Less is known about whether the stellar, atomic-gas, total-gas, and dark matter relations evolve in parallel, or about how the galaxy-by-galaxy correspondence between their angular-momentum residuals changes with epoch.

In this work, the SIMBA cosmological hydrodynamical simulation \citep{Dave2019} is used to study the angular momentum of the stellar, total-gas, H\,{\sc i}, and dark matter components of galaxies and haloes at $z=0$, 0.5, 1, and 2.
{The total-gas and H\,{\sc i} measurements use the gas elements assigned to each galaxy by \textsc{Caesar} within a spherical aperture of eight stellar half-mass radii. Total gas uses the full mass of each element, including any ionised material, while the H\,{\sc i} measurement uses its atomic hydrogen mass. The galaxy finder's density and phase-space criteria favour dense gas in or near the disc.}
The analysis addresses three related questions. First, how do the component-specific \jm\ relations differ at the present day and how do they evolve with redshift? Second, do galaxies that lie above or below the stellar \jmstar\ relation show corresponding offsets in the angular momentum of their gas or dark matter halo, and does this correspondence evolve? Third, at fixed stellar mass, is stellar specific angular momentum more closely associated with gas content or with stellar structure? The analysis is deliberately restricted to well-centred systems selected using a common centre-of-mass--peak-density criterion, allowing the same quality selection to be propagated consistently through the different comparisons.

The structure of this paper is as follows. Section~\ref{sec:data} presents the simulation data, while the methods used to measure angular momentum and define the analysis samples are described in Section~\ref{sec:methods}. The component-specific $j$--$M$ relations, angular-momentum residual comparisons, and associations with gas content and stellar structure are presented in Section~\ref{sec:results}. The results are discussed in Section~\ref{sec:discussion}, and the main conclusions are summarised in Section~\ref{sec:conclusions}.

\section{Data}
\label{sec:data}

The galaxy sample used in this work is drawn from the SIMBA cosmological hydrodynamical simulations. SIMBA is evolved using the meshless finite-mass hydrodynamics solver implemented in \textsc{Gizmo}, and includes prescriptions for radiative cooling, star formation, stellar evolution and feedback, black-hole growth, and AGN feedback. Star formation follows an $\mathrm{H}_2$-based prescription and assumes a Chabrier stellar initial mass function \citep{Chabrier2003}. The analysis uses snapshots 151, 124, 104, and 078 of the fiducial m25n512--s50 run, corresponding to $z=0$, 0.5, 1, and 2, respectively. The simulation volume is a periodic cube of side length $25\,h^{-1}\,\mathrm{Mpc}$ containing $512^3$ dark matter particles and initially $512^3$ gas resolution elements. The dark matter and initial gas-particle mass resolutions are approximately $1.2\times10^7\,\mathrm{M_\odot}$ and $2.28\times10^6\,\mathrm{M_\odot}$, respectively.

{In SIMBA, the neutral hydrogen abundance is calculated during the simulation using the \textsc{Grackle} cooling and chemistry library \citep{Dave2019}. The model assumes a spatially uniform ionising background \citep{haardt2012}, with local attenuation by self-shielding following \citet{rahmati2013}. The molecular hydrogen fraction used in the star formation prescription is estimated from the local gas column density and metallicity using the subgrid model of \citet{krumholz2011}, as implemented in SIMBA by \citet{Dave2019}. At the resolution of this simulation, the internal structure of the cold interstellar medium is unresolved. Gas structure below the resolution scale can affect shielding and the resulting radial distribution of H\,{\sc i}, with implications for the measured specific angular momentum because gas at larger radii contributes more angular momentum per unit mass at a given tangential speed.}

Galaxies and their host dark matter haloes are identified using \textsc{Caesar}, a particle-based analysis package applied to the SIMBA snapshots. The $z=0$ m25n512 catalogue contains 5218 galaxies. For each galaxy, \textsc{Caesar} provides both global properties and the indices of the simulation particles associated with the system. The catalogue also specifies the host halo of each galaxy and whether the galaxy is the central system within that halo. The analysis makes use of both the global quantities stored in the \textsc{Caesar} catalogue and the underlying particle data from the SIMBA snapshots. For each galaxy, catalogue quantities such as stellar mass, H\,{\sc i} mass, star-formation rate, stellar half-mass radius, position, stellar bulge-to-total mass ratio, and the identity of the parent dark matter halo are extracted. These catalogue measurements are used primarily for sample construction, for associating galaxies with their host haloes, and for the structural analysis described below.

The particle-level measurements used in the angular-momentum analysis are extracted directly from the SIMBA snapshots. For every galaxy, the \textsc{Caesar} stellar-particle list is used to retrieve the masses, three-dimensional positions, and three-dimensional velocities of its star particles. {Both gas measurements start from the \textsc{Caesar} galaxy gas-particle list. The six-dimensional galaxy finder considers gas elements with hydrogen number densities $n_{\rm H}>0.13\,\mathrm{cm}^{-3}$. The catalogue H\,{\sc i} mass used for sample selection is computed separately by assigning H\,{\sc i} from a wider set of host-halo gas elements to galaxies.} H\,{\sc i} is not represented by a separate particle species in SIMBA. Instead, each gas resolution element carries information describing its neutral atomic-hydrogen content. For each gas particle associated with a galaxy, its H\,{\sc i} mass is calculated as
\begin{equation}
    m_{\rm HI} = X_{\rm H}\,f_{\rm HI}\,m_{\rm gas},
\end{equation}
where $m_{\rm gas}$ is the total gas-particle mass, $f_{\rm HI}$ is its atomic neutral-hydrogen fraction, and $X_{\rm H}$ is the hydrogen mass fraction adopted by the simulation. The positions and velocities of the H\,{\sc i} component are therefore those of the corresponding gas particles, while their masses are weighted by their individual H\,{\sc i} contents. {Molecular hydrogen contributes through the full gas-particle mass used for the total-gas measurement.} The dark matter component is treated differently because dark matter particles are associated with haloes rather than with individual \textsc{Caesar} galaxies. For each galaxy selected for a galaxy--halo comparison, the dark matter particle indices are therefore taken from its associated host halo. The masses, positions, and velocities of these particles are then extracted directly from the simulation snapshot. For the principal galaxy--halo comparisons in this work, the analysis is restricted to central galaxies, thereby providing an unambiguous one-to-one association between a galaxy and its host halo.

\section{Methods}
\label{sec:methods}

{The analysis uses four individual simulation snapshots at $z=0$, 0.5, 1, and 2. These epochs provide a present-day reference and three earlier points at which to compare the angular-momentum relations. Each snapshot is analysed at its output redshift, so there are no redshift bin widths. The same catalogue mass cuts are applied at every epoch.}

The angular momentum contained in the stellar, total-gas, H\,{\sc i}, and dark matter components of galaxies and haloes is calculated using both \textsc{Caesar} catalogue quantities and particle lists. To ensure that the galaxies are meaningfully numerically resolved, only systems with catalogue masses $M_{\rm HI}\geq1.25\times10^8$~\msun\ and $M_\star\geq7.25\times10^8$~\msun\ are retained. Furthermore, as mentioned previously, only central galaxies are considered. For a particular mass component to be analysed, at least 100 associated particles are required before any further measurements are made.

\begin{table*}
\centering
\caption{Properties of the matched stellar--H\,{\sc i} samples and the post-selection stellar samples at each snapshot. Entries give medians with the 16th and 84th percentiles in brackets. Stellar and H\,{\sc i} masses are measured within $3R_{\rm e,\star}$ and $8R_{\rm e,\star}$, respectively, with the same particle selections as for the angular-momentum measurements. The stellar bulge-to-total mass ratio $B/T$ is taken from the \textsc{Caesar} catalogue.}
\label{tab:sample_properties}
\begin{tabular}{@{}crccrc@{}}
\hline
 & \multicolumn{3}{c}{Matched stellar--H\,{\sc i} sample} & \multicolumn{2}{c}{Selected stellar sample} \\
\cline{2-4}\cline{5-6}
$z$ & $N$ & $\log_{10}(M_\star/{\rm M}_\odot)$ & $\log_{10}(M_{\rm HI}/M_\star)$ & $N$ & $B/T$ \\
\hline
0.0 & 204 & $9.14\ [8.88,\,9.45]$ & $-1.21\ [-1.49,\,-0.86]$ & 413 & $0.87\ [0.61,\,0.94]$ \\
0.5 & 116 & $9.30\ [8.84,\,9.56]$ & $-0.56\ [-1.38,\,-0.09]$ & 406 & $0.87\ [0.66,\,0.94]$ \\
1.0 & 101 & $9.28\ [8.90,\,9.87]$ & $-0.13\ [-0.65,\,\phantom{-}0.17]$ & 254 & $0.82\ [0.56,\,0.94]$ \\
2.0 &  19 & $9.55\ [9.14,\,10.42]$ & $-0.06\ [-0.73,\,\phantom{-}0.19]$ & 86 & $0.69\ [0.38,\,0.88]$ \\
\hline
\end{tabular}
\end{table*}

A spatial aperture is defined separately for each of the mass components considered. For the stellar component, only particles within three times the stellar half-mass radius are used to calculate the angular momentum, while both the total-gas and H\,{\sc i} components are measured within eight times the stellar half-mass radius. The stellar half-mass radius, denoted $R_{\rm e,\star}$, is taken from the \textsc{Caesar} catalogue. For dark matter haloes, particles within $R_{200{\rm c}}$ are considered, where $R_{200{\rm c}}$ is the radius within which the mean enclosed mass density is 200 times the critical density of the Universe.

For each mass component, the mass-weighted centre-of-mass position is first calculated and used to define the reference frame for the angular-momentum measurement. The centre-of-mass position is subtracted from every particle position such that the particle distribution is centred at $(0,0,0)$. The three-dimensional distance of every particle from this centre is then calculated, and the appropriate spatial aperture is imposed: $3R_{\rm e,\star}$ for stars, $8R_{\rm e,\star}$ for both total gas and H\,{\sc i}, and $R_{200{\rm c}}$ for dark matter. A minimum of 100 particles is again required after this aperture selection. The mass-weighted bulk velocity of each mass component is calculated from the particles remaining within the adopted aperture and subtracted from the corresponding particle velocities, yielding velocities measured relative to the bulk motion of the mass component.

For each particle remaining within the aperture, the magnitude of its angular momentum is calculated as
\begin{equation}
J_i=m_i\left|\vec{r_i}\times\vec{v_i}\right|,
\end{equation}
where $m_i$ is the mass assigned to particle $i$, $\vec{r_i}$ is its position relative to the centre of mass, and $\vec{v_i}$ is its velocity after subtraction of the mass-weighted bulk velocity. For the stellar, total-gas, and dark matter components, $m_i$ corresponds to the relevant particle mass. For the H\,{\sc i} component, $m_i$ instead corresponds to the atomic neutral-hydrogen mass associated with each gas particle. The total angular-momentum measure within the aperture is calculated by summing the magnitudes of the individual particle angular momenta,
\begin{equation}
J=\sum_i J_i,
\end{equation}
and the corresponding specific angular momentum is
\begin{equation}
j=\frac{J}{M},
\end{equation}
where $M$ is the total mass of the relevant component contained within the adopted aperture. The resulting specific angular momenta have units of $\mathrm{kpc\,km\,s^{-1}}$.

{At $z=0$, increasing the aperture from $8R_{\rm e,\star}$ to $12R_{\rm e,\star}$ within the same galaxy gas-particle lists produced no measurable change in the specific angular momentum of either H\,{\sc i} or total gas. This tests convergence for the gas already assigned to each galaxy. Increasing the stellar aperture from $3R_{\rm e,\star}$ to $5R_{\rm e,\star}$ increased $j_\star$ in only 43 of the 413 selected galaxies, with a maximum increase of $0.05$ dex.}

To preferentially select dynamically regular and well-centred systems, a second estimate is also made of the centre of each stellar, total-gas, H\,{\sc i}, or dark matter mass distribution. This is an estimate of the position of the peak density of the particle distribution, obtained by generating two-dimensional histograms of the particle positions in each of the $xy$, $xz$, and $yz$ planes. The projected density distributions are lightly smoothed where sufficient histogram bins are available, after which the position of the maximum-density bin is identified. There are consequently two independent measurements of the peak-density position along each spatial axis. These are averaged to yield a single $x$, $y$, and $z$ coordinate for the three-dimensional peak-density position. The three-dimensional separation between the centre-of-mass and peak-density positions is then calculated. When constructing the final samples for the different $j$--$M$ relations, only objects for which this separation is less than $0.1R_{\rm e,\star}$ for the stellar component, less than $0.2R_{\rm e,\star}$ for the total-gas and H\,{\sc i} components, or less than $0.1R_{200{\rm c}}$ for the dark matter component are retained. This criterion is intended to exclude strongly disturbed or poorly centred systems rather than to provide a formal halo-relaxation classification.

The analysis therefore proceeds in three distinct stages. First, $j$ and $M$ are measured within the adopted aperture for every sufficiently resolved object for which the calculation can be made. Second, the centre-of-mass--peak-density criterion is applied separately to each mass component, producing the component-specific samples used for the fitted $j$--$M$ relations. Third, analyses that compare two components on a galaxy-by-galaxy basis use only the intersection of the corresponding post-selection ID lists. Thus, for example, a stellar--H\,{\sc i} comparison contains only systems that pass both the stellar and H\,{\sc i} centring criteria. The same matched samples are used for the angular-momentum residual comparisons and for the corresponding gas-fraction analyses. These  component-specific selection criteria can produce substantially different sample sizes.

{Table~\ref{tab:sample_properties} summarises the aperture stellar masses and H\,{\sc i}-to-stellar mass ratios in the matched stellar--H\,{\sc i} samples. The catalogue stellar bulge-to-total mass ratio, $B/T$, characterises stellar structure in the post-selection stellar sample at each redshift. These galaxies all meet the catalogue H\,{\sc i} mass cut. The median aperture H\,{\sc i}-to-stellar mass ratio is higher in the earlier matched samples, and the median $B/T$ is lower in the earlier stellar samples. These comparisons describe the populations selected independently at each snapshot. The catalogue H\,{\sc i} mass cut limits the representation of H\,{\sc i}-poor centrals, and the matched stellar--H\,{\sc i} sample at $z=2$ contains only 19 galaxies.}

\section{Results}
\label{sec:results}

\subsection{$j$--$M$ relations and their evolution}
\label{sec:jm_relations}

\begin{figure*}
\centering
\includegraphics[width=2\columnwidth]{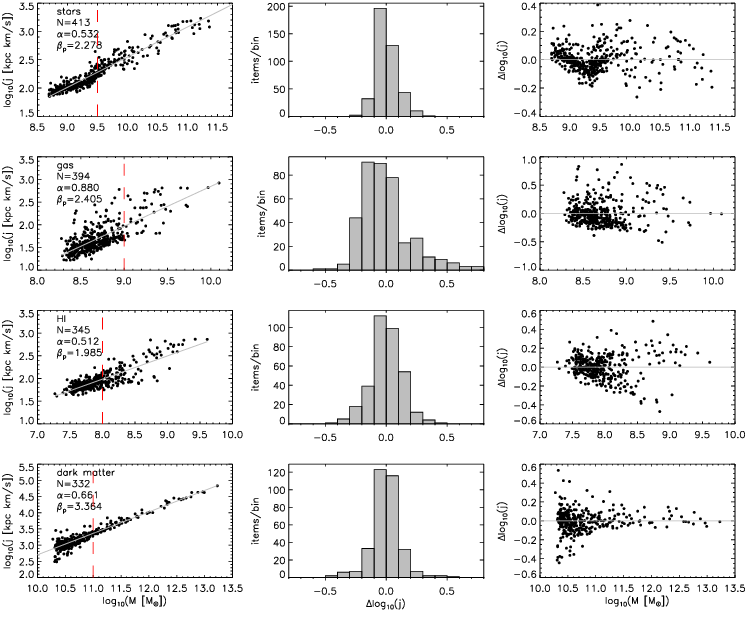}
\caption{Specific angular-momentum--mass relations for the stellar, total-gas, H\,{\sc i}, and dark matter components of the SIMBA systems at $z=0$. From top to bottom, the rows show the stellar, total-gas, H\,{\sc i}, and dark matter results, respectively. The left-hand panels show $\log_{10}j$ as a function of $\log_{10}M$, with the solid grey lines representing the best-fitting power-law relations.  The red-dashed vertical lines represent the adopted mass pivot, $M_p$. The middle panels show the distributions of residuals about the corresponding best-fitting relations, while the right-hand panels show these residuals as a function of $\log_{10}(M/M_{\odot})$.}
\label{j-M_relations}
\end{figure*}

The $j$--$M$ relations for the stellar, total-gas, and  H\,{\sc i} components of galaxies, and for their dark matter haloes, are shown at $z=0$ in the left-hand column of Figure~\ref{j-M_relations}. The middle column shows the distributions of residuals about the corresponding best-fitting relations, while the right-hand column shows these residuals as a function of $\log_{10}(M/M_{\odot})$.

For each relation shown in Figure~\ref{j-M_relations}, the overlaid solid grey line represents the best-fitting power-law model,
\begin{equation}
\log_{10}\left(\frac{j}{\mathrm{kpc\,km\,s^{-1}}}\right)
=
\alpha\log_{10}\left(\frac{M}{M_p}\right)+\beta_p,
\end{equation}
where $M_p$ is a component-dependent pivot mass and $\beta_p$ is the predicted value of $\log_{10}j$ at $M=M_p$. The adopted pivot masses are $10^{9.5}$, $10^{8.0}$, $10^{9.5}$, and $10^{11.0}\,\mathrm{M_\odot}$ for the stellar, H\,{\sc i}, total-gas, and dark matter components, respectively, and are held fixed at all redshifts. For each component, the pivot is chosen as the next highest half-dex value above the median of its $z=0$ $\log_{10}M$ distribution. This places the fitted normalisation within or close to the mass range directly sampled by the data while retaining simple, fixed reference masses. Uncertainties on the fitted parameters are estimated using repeated random subsampling: the power-law model is fitted to 500 randomly selected subsets, each containing 75 per cent of the relevant sample, and half of the difference between the 84th and 16th percentiles is adopted as a $1\sigma$-equivalent uncertainty estimate. For each $j$--$M$ relation, residuals are calculated as the differences between the measured specific angular momenta and those predicted by the best-fitting relation. The characteristic scatter listed in Table~\ref{table_redshift_jm} is similarly quantified as half of the difference between the 84th and 16th percentiles of the residual distribution.

\begin{table*}
\centering
\caption{Evolution of the best-fitting $j$--$M$ relations from $z=0$ to $z=2$. The pivot masses are fixed at $M_p=10^{9.5}$, $10^{8.0}$, $10^{9.5}$, and $10^{11.0}\,\mathrm{M_\odot}$ for the stellar, H\,{\sc i}, total-gas, and dark matter components, respectively. Parameter uncertainties correspond to half of the 16th--84th percentile range obtained from 500 random 75 per cent subsamples. The quoted scatter is half of the 16th--84th percentile range of the residual distribution.}
\label{table_redshift_jm}
\begin{tabular}{clcccc}
\hline
$z$ & Component & $N$ & $\alpha$ & $\beta_p$ & Scatter (dex) \\
\hline
0
& Stars       & 413 & $0.532 \pm 0.005$ & $2.279 \pm 0.003$ & 0.080 \\
& Total gas   & 394 & $0.880 \pm 0.025$ & $2.406 \pm 0.022$ & 0.189 \\
& H\,{\sc i}  & 345 & $0.512 \pm 0.014$ & $1.986 \pm 0.004$ & 0.120 \\
& Dark matter & 332 & $0.662 \pm 0.011$ & $3.364 \pm 0.003$ & 0.089 \\
\hline
0.5
& Stars       & 406 & $0.504 \pm 0.007$ & $2.301 \pm 0.003$ & 0.082 \\
& Total gas   & 338 & $0.540 \pm 0.027$ & $2.250 \pm 0.016$ & 0.138 \\
& H\,{\sc i}  & 192 & $0.144 \pm 0.021$ & $2.068 \pm 0.010$ & 0.153 \\
& Dark matter & 660 & $0.679 \pm 0.012$ & $3.698 \pm 0.009$ & 0.155 \\
\hline
1
& Stars       & 254 & $0.458 \pm 0.008$ & $2.362 \pm 0.005$ & 0.115 \\
& Total gas   & 206 & $0.522 \pm 0.038$ & $2.264 \pm 0.013$ & 0.151 \\
& H\,{\sc i}  & 164 & $0.241 \pm 0.038$ & $2.014 \pm 0.033$ & 0.151 \\
& Dark matter & 466 & $0.786 \pm 0.016$ & $3.744 \pm 0.006$ & 0.150 \\
\hline
2
& Stars       & 86  & $0.419 \pm 0.013$ & $2.533 \pm 0.010$ & 0.174 \\
& Total gas   & 52  & $0.447 \pm 0.099$ & $2.421 \pm 0.023$ & 0.261 \\
& H\,{\sc i}  & 37  & $0.122 \pm 0.049$ & $2.270 \pm 0.065$ & 0.190 \\
& Dark matter & 188 & $0.846 \pm 0.034$ & $3.908 \pm 0.023$ & 0.193 \\
\hline
\end{tabular}
\end{table*}

At $z=0$, the measured relations are each well described by a single, unbroken power law across the mass ranges considered. The stellar and H\,{\sc i} relations have very similar slopes, with $\alpha=0.532\pm0.005$ and $0.512\pm0.014$, respectively, while the total-gas relation is substantially steeper, with $\alpha=0.880\pm0.025$. The stellar slope is consistent with empirical measurements from the literature. For a sample of 92 nearby galaxies with high-quality rotation curves, \citet{posti_2018b} measured a \jmstar\ relation with slope $\alpha=0.55\pm0.02$ and an orthogonal intrinsic scatter of 0.17 dex. More recently, using much larger samples of galaxies from the ALFALFA survey \citep{haynes_2018}, \citet{elson_2024a} measured $\alpha$ values in the range 0.54--0.57, with scatters as low as $\sim0.08$~dex. The SIMBA \jmstar\ relation presented here is therefore in good agreement with these empirical measurements. {At a common component mass of $M=10^{9.5}\,\mathrm{M_\odot}$, the stellar and H\,{\sc i} fits give $\log_{10}j_\star\simeq2.279$ and $\log_{10}j_{\rm HI}\simeq2.754$, respectively. The difference of approximately 0.48 dex corresponds to a factor of $\sim3$ between the fitted relations at equal component mass. In Fig.~2 of \citet{mancerapina2021}, the observed H\,{\sc i}-based gas-to-stellar ratios cluster around 2. However, those ratios compare the measured specific angular momenta of the two components within individual galaxies, at their respective component masses.} The dark matter relation is appreciably steeper than the stellar and H\,{\sc i} relations, and its best-fitting slope, $\alpha=0.662\pm0.011$, is closely consistent with the canonical value of $2/3$. The total-gas relation is both the steepest and the broadest of the four present-day relations, with a residual scatter of 0.189 dex compared with 0.080, 0.120, and 0.089 dex for the stellar, H\,{\sc i}, and dark matter components, respectively.

{The $z=0$ H\,{\sc i} slope of $0.512\pm0.014$ is shallower than the atomic-gas slope of $1.02\pm0.04$ measured by \citet{mancerapina2021a} from resolved H\,{\sc i} surface-density profiles and rotation curves. Across the 345 SIMBA galaxies in the fitted H\,{\sc i} sample, the median ratio of the H\,{\sc i} mass measured within $8R_{\rm e,\star}$ to the catalogue H\,{\sc i} mass is 12.4 per cent. The catalogue can include H\,{\sc i} outside the measurement aperture \citep{hank2025}. The different particle selection can also under-sample diffuse H\,{\sc i} in the outer disc, where the large radii can give the gas a substantial contribution to the angular momentum. This is a plausible contributor to the slope discrepancy. Its effect on the slope depends on how the omitted gas changes both $M_{\rm HI}$ and $j_{\rm HI}$ across the mass range.}

{SIMBA allows us to select H\,{\sc i} by the volume density and galaxy membership of the gas elements that carry it. The \textsc{Caesar} selection preferentially samples dense gas in or near the disc. Applying an equivalent selection to resolved 21-cm observations would require modelling to infer the volume densities and galaxy membership of the emitting gas. For this selected H\,{\sc i}, the $z=0$ \jm\ slope of $0.512\pm0.014$ is close to the stellar slope of $0.532\pm0.005$.}

{The total-gas slope of $0.880\pm0.025$ uses the full masses of gas elements drawn from the same galaxy gas lists. Weighting each element by its H\,{\sc i} mass changes both the mass and specific angular momentum, and the two fits also use different samples after the component-specific centring cuts. The full particle masses include any ionised material carried by the selected gas. A comparison with a combined H\,{\sc i} and $\mathrm{H}_2$ relation would require summing the atomic and molecular masses and angular momenta galaxy by galaxy, using consistent apertures and definitions, and fitting the resulting $j$--$M$ relation. The two component slopes alone cannot determine the slope of the combined relation because the relative contributions of atomic and molecular gas to the mass and angular momentum vary across galaxies.}

\begin{figure*}
    \centering
    \includegraphics[width=2\columnwidth]{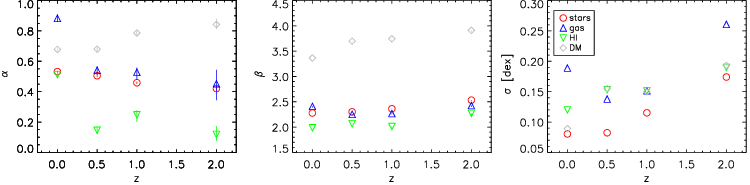}
    \caption{Evolution of the best-fitting $j$--$M$ relations between $z=0$ and $z=2$. The panels show the fitted slope $\alpha$, normalisation $\beta_p$, and residual scatter as functions of redshift for the stellar (circles), total-gas (upward triangles), H\,{\sc i} (downward triangles), and dark matter (diamonds) components. The same component-specific pivot mass is used at every redshift.}
    \label{fig:redshift_jm_evolution}
\end{figure*}

The evolution of the fitted relations is shown in Figure~\ref{fig:redshift_jm_evolution}. The \jmstar\ relation is remarkably persistent over the full redshift interval considered. A well-defined relation is already present at $z=2$, and its evolution towards the present day is comparatively smooth. Starting from $z=0$, the fitted slope decreases from $\alpha=0.532\pm0.005$ to $0.504\pm0.007$ at $z=0.5$, $0.458\pm0.008$ at $z=1$, and $0.419\pm0.013$ at $z=2$. Over the same sequence, the residual scatter increases from 0.080 dex at $z=0$ to 0.174 dex at $z=2$, while the normalisation at the fixed stellar pivot mass increases from $\beta_p=2.279$ to 2.533. The stellar relation therefore retains the same broad power-law form over this entire period while gradually steepening and tightening towards low redshift.

The total-gas relation evolves quite differently. At $z=0$ its fitted slope is $\alpha=0.880\pm0.025$, compared with $0.540\pm0.027$ at $z=0.5$, $0.522\pm0.038$ at $z=1$, and $0.447\pm0.099$ at $z=2$. The three higher-redshift slopes are broadly similar given the uncertainties, while the $z=0$ relation is qualitatively steeper. Its scatter also changes substantially, although not monotonically, taking values of 0.189 dex at $z=0$, 0.138 dex at $z=0.5$, 0.151 dex at $z=1$, and 0.261 dex at $z=2$. The available redshift sampling shows that the strong steepening of the total-gas relation occurs somewhere between $z=0.5$ and the present day, but does not establish whether this evolution is gradual or occurs over a narrower interval in cosmic time.

{An even stronger change is seen in the H\,{\sc i} relation for the selected galactic gas.} At $z=0$, its slope, $\alpha=0.512\pm0.014$, is very similar to that of the stellar relation. At all three earlier epochs, however, the H\,{\sc i} relation is substantially shallower, with $\alpha=0.144\pm0.021$ at $z=0.5$, $0.241\pm0.038$ at $z=1$, and $0.122\pm0.049$ at $z=2$. The evolution at $z\geq0.5$ is not monotonic, but all three higher-redshift measurements are clearly distinct from the present-day relation.  {The stellar and selected H\,{\sc i} slopes are similar at the present day and differ at all three earlier epochs.} {Both the H\,{\sc i} and total-gas relations show their largest measured steepening between $z=0.5$ and $z=0$. Their relative timing within this interval remains unresolved.}  

The dark matter relation remains well defined at all four redshifts but evolves in the opposite sense to the stellar relation, becoming progressively steeper towards earlier times. Its slope increases from $\alpha=0.662\pm0.011$ at $z=0$ to $0.679\pm0.012$ at $z=0.5$, $0.786\pm0.016$ at $z=1$, and $0.846\pm0.034$ at $z=2$. The residual scatter is also larger at earlier epochs, increasing from 0.089 dex at $z=0$ to approximately 0.15--0.19 dex at $z\geq0.5$. Visual inspection of the higher-redshift relations reveals a small number of systems with exceptionally large deviations from the best-fitting relation, particularly at $z=0.5$ and $z=2$. Since the quoted scatter is based on the central 68 per cent of the residual distribution rather than an rms statistic, these small numbers of extreme systems do not dominate the reported scatter.

The number of systems contributing to each relation also varies substantially with redshift. For the baryonic components, the samples become progressively smaller towards $z=2$, falling from 413 to 86 galaxies for the stellar relation, from 394 to 52 for total gas, and from 345 to 37 for H\,{\sc i}. The dark matter sample does not vary monotonically, but is likewise substantially smaller by $z=2$. This variation reflects both the evolving underlying galaxy population and the application of the fixed selection criteria at each epoch. In particular, more high-redshift systems may fail the requirement that the centre-of-mass and peak-density positions agree within the adopted tolerance as disturbed or poorly centred systems become more common, although the relative contribution of this effect is not quantified here. The higher-redshift relations should therefore be interpreted as describing the subset of galaxies and haloes satisfying the same regularity criteria applied at $z=0$.

The persistence of the \jmstar\ relation to high redshift is broadly consistent with previous observational and theoretical studies, although the amount of inferred evolution differs between samples and methodologies. Using integral-field spectroscopy of star-forming galaxies over $0.3\lesssim z\lesssim1.7$, \citet{swinbank2017} found a relation close to $j_\star\propto M_\star^{2/3}$, but with a normalisation that decreases approximately as $(1+z)^{-1}$. By contrast, \citet{tiley2021}, after carefully matching samples and analysis methods at $z\simeq0$, 0.9, and 1.5, found that the median \jmstar\ relation of typical star-forming galaxies changes little with redshift, with its normalisation depending more strongly on how disc-like a galaxy is than on epoch.

{At $z=1$, the SIMBA stellar slope of $0.458\pm0.008$ agrees with the $0.44\pm0.06$ measured by \citet{mancerapina2026} for main-sequence discs at $z=0.9$.
At their pivot mass of $M_\star=10^{10.5}\,\mathrm{M_\odot}$, the SIMBA fit lies 0.04~dex below their relation.
The fitted SIMBA $j_\star$ at this mass increases by only 0.01~dex from $z=0$ to $z=1$. Over a similar interval, \citet{mancerapina2026} found a decrease of approximately 0.2~dex relative to their local disc sample.
With the slope fixed to its local value of 0.55, \citet{marasco2019} found little evolution. Their F160W measurements imply a value of $j_\star$ about 0.30~dex above the SIMBA fit at the same mass.
At $z=2$, the SIMBA slope of $0.419\pm0.013$ is steeper than the $0.25\pm0.15$ measured by \citet{espejosalcedo2025} for 24 rotating discs, a difference of about 1.1 times the quoted observational uncertainty. The SIMBA fit lies 0.05~dex below their relation at $10^{10.5}\,\mathrm{M_\odot}$.
The observational estimates trace ordered disc rotation. For each well-centred central galaxy in SIMBA, $j_\star$ is calculated by summing the magnitudes of the stellar particles' angular momenta and dividing by the enclosed stellar mass.}

Semi-analytic modelling by \citet{zoldan2019} likewise predicts relatively little evolution in the \jmstar\ relation of star-forming and late-type galaxies out to $z\sim2$. In the EAGLE simulations, \citet{lagos2017} found a well-defined \jmstar\ relation over $0\leq z\leq3$, together with evolution in its normalisation and dependencies on morphology and gas content. The present SIMBA results are broadly consistent with this picture: a clear \jmstar\ relation is already established at $z=2$ and subsequently evolves smoothly, becoming progressively steeper and tighter towards the present day. The gaseous components, however, behave quite differently.  \citet{lagos2017} also found evolution in the angular-momentum relations of gaseous components in EAGLE, although the comparison is not direct because of differences in gas definitions, galaxy selection, and angular-momentum measurements. 

\subsection{Angular-momentum residual correlations and their evolution}
\label{sec:residuals}

\begin{figure*}
    \centering
    \includegraphics[width=2\columnwidth]{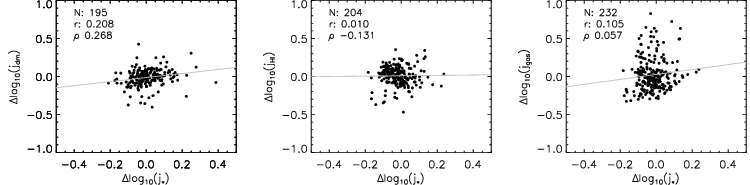}
\caption{Comparison of residuals about the stellar, total-gas, H\,{\sc i}, and dark matter $j$--$M$ relations at $z=0$. Residuals for the dark matter, H\,{\sc i}, and total-gas components are shown as functions of $\Delta\log_{10}j_\star$ for galaxies present in both of the relevant post-selection component samples. Solid lines show the best-fitting linear relations. The number of galaxies in each matched sample, together with the Pearson correlation coefficient, $r$, and Spearman rank correlation coefficient, $\rho$, is given in the upper-left corner of each panel.}
    \label{fig:residual_comparison}
\end{figure*}

To investigate whether galaxies that lie above or below the \jmstar\ relation also tend to lie above or below the corresponding total-gas, H\,{\sc i}, or dark matter relations, residuals for each mass component are calculated as
\begin{equation}
\Delta \log_{10} j =
\log_{10} j -
\left[
\alpha\log_{10}\left(\frac{M}{M_p}\right)+\beta_p
\right],
\end{equation}
where $\alpha$ and $\beta_p$ are the best-fitting parameters of the corresponding $j$--$M$ relation and $M_p$ is the component-specific pivot mass defined above. At every redshift, only galaxies present in both of the relevant post-selection component samples are included. A linear relation is fitted for each comparison, and Pearson and Spearman correlation coefficients are also calculated. Uncertainties on the fitted parameters are estimated from repeated random subsampling in the same manner as for the $j$--$M$ relations. The rms vertical residual about each fitted line is used as a measure of the dispersion about the linear relation. The $z=0$ residual comparisons are shown in Figure~\ref{fig:residual_comparison}, and the results at all four redshifts are summarised in Table~\ref{tab:redshift_residuals}.

\begin{table*}
\centering
\caption{Evolution of the correlations between stellar angular-momentum residuals and those of the dark matter, H\,{\sc i}, and total-gas components. The columns $m$ and $b$ give the slope and intercept of the best-fitting linear relation. Uncertainties on $m$ and $b$ are half the difference between the 84th and 16th percentiles obtained from repeated random subsampling. The final column gives the rms vertical residual about the best-fitting line.}
\label{tab:redshift_residuals}
\begin{tabular}{clrrrrrr}
\hline
$z$ & Component & $N$ & $r$ & $\rho$ & $m$ & $b$ & rms (dex)\\
\hline
0.0 & Dark matter & 196 &  0.140 &  0.269 & $ 0.229\pm0.068$ & $-0.0106\pm0.0057$ & 0.136\\
    & H\,{\sc i}  & 204 &  0.010 & -0.131 & $ 0.019\pm0.086$ & $ 0.0095\pm0.0054$ & 0.126\\
    & Total gas   & 232 &  0.105 &  0.057 & $ 0.328\pm0.118$ & $ 0.0265\pm0.0087$ & 0.214\\[1mm]
0.5 & Dark matter & 388 & -0.047 & -0.082 & $-0.169\pm0.088$ & $ 0.0009\pm0.0108$ & 0.357\\
    & H\,{\sc i}  & 116 &  0.078 & -0.231 & $ 0.251\pm0.220$ & $ 0.0157\pm0.0159$ & 0.215\\
    & Total gas   & 211 &  0.124 & -0.027 & $ 0.331\pm0.125$ & $ 0.0124\pm0.0088$ & 0.169\\[1mm]
1.0 & Dark matter & 247 &  0.087 &  0.085 & $ 0.181\pm0.058$ & $ 0.0028\pm0.0098$ & 0.271\\
    & H\,{\sc i}  & 101 &  0.615 &  0.287 & $ 1.602\pm0.168$ & $ 0.0701\pm0.0149$ & 0.165\\
    & Total gas   & 122 &  0.547 &  0.354 & $ 1.408\pm0.104$ & $ 0.0704\pm0.0110$ & 0.162\\[1mm]
2.0 & Dark matter &  86 &  0.070 &  0.043 & $ 0.163\pm0.169$ & $-0.0113\pm0.0239$ & 0.374\\
    & H\,{\sc i}  &  19 &  0.345 &  0.212 & $ 0.932\pm0.524$ & $ 0.1334\pm0.0891$ & 0.192\\
    & Total gas   &  29 &  0.649 &  0.629 & $ 1.860\pm0.226$ & $ 0.2309\pm0.0455$ & 0.228\\
\hline
\end{tabular}
\end{table*}

At $z=0$, there is little evidence for a close correspondence between the stellar angular-momentum residual and those of the other mass components. A weak positive association is found between the stellar and dark matter residuals. For the 196 galaxies in this matched sample, $r=0.140$ and $\rho=0.269$, while the best-fitting relation has slope $m_{\rm DM}=0.229\pm0.068$ and an rms vertical residual of 0.136 dex. Galaxies with higher-than-average stellar specific angular momentum therefore show some tendency to reside in haloes with higher-than-average specific angular momentum, although the correspondence remains weak and exhibits substantial scatter. The stellar and H\,{\sc i} residuals show essentially no correlation: for the 204 galaxies in the matched sample, $r=0.010$ and $\rho=-0.131$, and the fitted slope is fully consistent with zero. The total-gas and stellar residuals likewise show little evidence for a meaningful correlation. For the 232 galaxies in the matched sample, $r=0.105$ and $\rho=0.057$. Despite the positive fitted slope, the point distribution is poorly represented by a straight line, with an rms vertical residual of 0.214 dex. The small Pearson and Spearman coefficients, together with the substantial dispersion about the fitted relation, indicate that the non-zero slope should not be interpreted as evidence for a strong galaxy-by-galaxy correspondence.

The clearest evolutionary behaviour is seen for the total gas. At $z=0$ and $z=0.5$, both correlation coefficients are close to zero despite the formally positive slopes of the fitted lines. A clear positive relation is present at $z=1$, and by $z=2$ both the Pearson and Spearman coefficients indicate a strong positive correspondence between the stellar and total-gas residuals. The stellar--total-gas residual coupling therefore appears to weaken substantially between $z=1$ and $z=0.5$. The small $z=2$ sample warrants caution, but the agreement between its Pearson and Spearman coefficients makes the high-redshift correlation reasonably compelling. The H\,{\sc i} behaviour is less clear. Little correspondence is evident at $z=0$ and $z=0.5$, while a positive association is apparent at $z=1$. The $z=2$ measurements are also suggestive of a positive relation, but only 19 galaxies enter this comparison and the fitted slope is correspondingly uncertain. Thus, while the H\,{\sc i} results are broadly compatible with stronger stellar--gas coupling at earlier times, they provide weaker evidence than the total-gas measurements. The dark matter residuals, by contrast, remain only weakly related to the stellar residuals at all four epochs, with no indication of the strong high-redshift coupling seen for the gas.

The stronger stellar--gas correspondence at earlier epochs may reflect a closer connection between the stellar component and the actively assembling gas reservoir when galaxies are rapidly forming stars. At later times, stellar angular momentum records the accumulated effects of star formation, mergers, and dynamical evolution, while the gas can continue to be modified by accretion, feedback, recycling, and changes in gas phase. These processes could progressively erase a simple galaxy-by-galaxy correspondence between their angular-momentum residuals. This interpretation is qualitatively consistent with simulation studies showing that the angular-momentum evolution of baryons becomes increasingly sensitive to gas accretion, feedback, star-formation history, morphology, and mergers \citep[e.g.][]{zavala2016,lagos2017,zjupa2017}. Those studies do not, however, measure the same residual--residual correlations considered here, so the comparison is necessarily qualitative.

\subsection{Gas content and stellar structure at fixed stellar mass}
\label{sec:baryonic_structure}

\begin{table*}
\centering
\caption{Partial Spearman rank correlations between stellar specific angular momentum and H\,{\sc i} fraction, total-gas fraction, and stellar bulge-to-total ratio after controlling for stellar mass. The final column gives the 16th--84th percentile interval obtained from repeated subsampling. Gas-fraction samples are intersections of the corresponding post-selection component samples, while the $B/T$ analysis uses the full post-selection stellar sample.}
\label{tab:partial_spearman}
\begin{tabular}{clrrc}
\hline
$z$ & Property $y$ & $N$ & $\rho_{\log_{10} j_\star,y\,.\,\log_{10} M_\star}$ & 16th--84th percentile \\
\hline
0.0 & $\log_{10}(M_{\rm HI}/M_\star)$  & 204 & -0.051 & $[-0.102,-0.007]$ \\
    & $\log_{10}(M_{\rm gas}/M_\star)$ & 232 & -0.178 & $[-0.223,-0.138]$ \\
    & $B/T$                             & 413 & -0.371 & $[-0.398,-0.336]$ \\[1mm]
0.5 & $\log_{10}(M_{\rm HI}/M_\star)$  & 116 & -0.099 & $[-0.176,-0.018]$ \\
    & $\log_{10}(M_{\rm gas}/M_\star)$ & 211 & -0.051 & $[-0.114,\phantom{-}0.004]$ \\
    & $B/T$                             & 406 & -0.486 & $[-0.508,-0.463]$ \\[1mm]
1.0 & $\log_{10}(M_{\rm HI}/M_\star)$  & 101 & \phantom{-}0.026 & $[-0.053,\phantom{-}0.092]$ \\
    & $\log_{10}(M_{\rm gas}/M_\star)$ & 122 & \phantom{-}0.050 & $[-0.021,\phantom{-}0.105]$ \\
    & $B/T$                             & 254 & -0.567 & $[-0.590,-0.544]$ \\[1mm]
2.0 & $\log_{10}(M_{\rm HI}/M_\star)$  & 19  & -0.032 & $[-0.205,\phantom{-}0.095]$ \\
    & $\log_{10}(M_{\rm gas}/M_\star)$ & 29  & \phantom{-}0.029 & $[-0.080,\phantom{-}0.091]$ \\
    & $B/T$                             & 86  & -0.728 & $[-0.744,-0.701]$ \\
\hline
\end{tabular}
\end{table*}

\begin{table}
\centering
\caption{Coefficients of the stellar angular momentum planes (equation~\ref{eq:stellar_planes}). The last two columns give the residual scatter in dex for the stellar-mass-only fit ($s_M$) and the plane ($s_{M,q}$), fitted to the same galaxies. Sample sizes are given in Table~\ref{tab:partial_spearman}.}
\label{tab:stellar_planes}
\begin{tabular}{@{}crrrrr@{}}
\hline
$z$ & $a$ & $b$ & $c$ & $s_M$ & $s_{M,q}$ \\
\hline
\multicolumn{6}{@{}l}{$q=B/T$} \\
0.0 & 0.4749 & $-0.3266$ & 2.5369 & 0.0804 & 0.0624 \\
0.5 & 0.4620 & $-0.4283$ & 2.6433 & 0.0823 & 0.0651 \\
1.0 & 0.4388 & $-0.5214$ & 2.7619 & 0.1151 & 0.0783 \\
2.0 & 0.3867 & $-0.6075$ & 2.9207 & 0.1741 & 0.0979 \\[1mm]
\multicolumn{6}{@{}l}{$q=\log_{10}(M_{\rm HI}/M_\star)$} \\
0.0 & 0.4653 & $\phantom{-}0.0284$ & 2.2739 & 0.0538 & 0.0538 \\
0.5 & 0.4741 & $-0.0039$ & 2.2713 & 0.0691 & 0.0681 \\
1.0 & 0.4501 & $-0.0102$ & 2.3081 & 0.0646 & 0.0644 \\
2.0 & 0.4205 & $\phantom{-}0.0038$ & 2.3988 & 0.0733 & 0.0743 \\[1mm]
\multicolumn{6}{@{}l}{$q=\log_{10}(M_{\rm gas}/M_\star)$} \\
0.0 & 0.4675 & $\phantom{-}0.0196$ & 2.2495 & 0.0545 & 0.0540 \\
0.5 & 0.4678 & $\phantom{-}0.0032$ & 2.2687 & 0.0588 & 0.0590 \\
1.0 & 0.4846 & $\phantom{-}0.0150$ & 2.3127 & 0.0601 & 0.0575 \\
2.0 & 0.4585 & $\phantom{-}0.0157$ & 2.4263 & 0.1071 & 0.1081 \\
\hline
\end{tabular}
\end{table}

The angular-momentum residual comparisons above ask whether the stellar and other mass components occupy corresponding positions relative to their own $j$--$M$ relations. {A separate question is whether stellar specific angular momentum is associated with gas content or stellar structure at fixed stellar mass. Partial Spearman rank correlations are used to test for monotonic associations between $x=\log_{10}j_\star$ and each property of interest, using the rank correlations of both variables with $z=\log_{10}M_\star$. The calculation is performed on ranks and requires no fit to the dependence of these properties on stellar mass.} For a quantity $y$, the partial coefficient is
\begin{equation}
\rho_{xy.z}=
\frac{\rho_{xy}-\rho_{xz}\rho_{yz}}
{\sqrt{(1-\rho_{xz}^{2})(1-\rho_{yz}^{2})}},
\end{equation}
where the $\rho$ values on the right-hand side are ordinary Spearman rank coefficients. For the gas-content analyses, $y=\log_{10}(M_{\rm HI}/M_\star)$ or $\log_{10}(M_{\rm gas}/M_\star)$, and only galaxies present in both of the corresponding post-selection component samples are used. The masses entering these ratios are the aperture masses measured together with the corresponding angular momenta: $M_\star$ within $3R_{\rm e,\star}$ and the H\,{\sc i} or total-gas mass within $8R_{\rm e,\star}$. Consequently, the sample sizes for the gas-fraction tests are identical to those of the corresponding stellar--gas residual comparisons. For the structural analysis, $y=B/T$ is taken directly from the \textsc{Caesar} catalogue and is available for every galaxy in the post-selection stellar sample. The 16th and 84th percentiles of the partial-correlation coefficient obtained from repeated subsampling are used to characterise its uncertainty. The resulting coefficients are listed in Table~\ref{tab:partial_spearman}.

{The gas-fraction results show little evidence for a strong or persistent association with stellar specific angular momentum once stellar mass is controlled. In particular, the H\,{\sc i} fractions refer to the aperture masses of atomic hydrogen carried by the selected galactic gas.} At $z=0$, the H\,{\sc i} fraction has only a very weak negative partial correlation, $\rho_{xy.z}=-0.051$, while the total-gas fraction shows a somewhat stronger but still modest anticorrelation, $\rho_{xy.z}=-0.178$. At $z=0.5$, the H\,{\sc i} coefficient remains weakly negative and the total-gas coefficient is close to zero. At $z=1$ both coefficients are consistent with little or no association, and the same is true at $z=2$, where the matched gas samples are in any case very small. There is therefore no evidence in these selected SIMBA systems for a monotonic strengthening of a gas-fraction--$j_\star$ relation with redshift. This is notably different from the evolution of the gas angular-momentum residuals in Section~\ref{sec:residuals}: at $z=1$ and $z=2$, the angular momentum of the total-gas component is closely related to the stellar angular-momentum residual even though the total amount of gas is not strongly associated with $j_\star$ at fixed $M_\star$.

The clearest and most systematic result is instead the relation with stellar structure. The partial correlation between $j_\star$ and $B/T$ is negative at every epoch and strengthens monotonically towards higher redshift, from $\rho_{xy.z}=-0.371$ at $z=0$ to $-0.486$ at $z=0.5$, $-0.567$ at $z=1$, and $-0.728$ at $z=2$. Thus, at fixed stellar mass, galaxies with higher stellar specific angular momentum are systematically more disc dominated, and this association is already strong by $z=2$. The result is qualitatively consistent with the broader literature linking scatter in the stellar \jmstar\ relation to morphology, stellar concentration, and bulge fraction \citep{obreschkow2014,cortese2016,elson_2024a}. Previous observational and simulation studies have also reported links between angular momentum and gas fraction \citep{lagos2017,mancerapina2021,hardwick2022,elson_2023}. In the present analysis, however, those gas-fraction associations are weak once the samples are restricted consistently by the component-specific centring criteria and stellar mass is controlled through a partial rank statistic. Differences in sample selection, gas definition, aperture, and statistical methodology therefore need to be borne in mind when comparing the strength of these trends across studies.

{\clubpenalty=10000
To quantify the dependence on each property directly, unweighted least-squares fits are performed independently at each redshift using
\begin{equation}
\log_{10}\!\left(\frac{j_\star}{\mathrm{kpc\,km\,s^{-1}}}\right)
= a\left[\log_{10}\!\left(\frac{M_\star}{\mathrm{M}_\odot}\right)-9.5\right]+bq+c,
\label{eq:stellar_planes}
\end{equation}
where $q$ is taken in turn to be $B/T$, $\log_{10}(M_{\rm HI}/M_\star)$ and $\log_{10}(M_{\rm gas}/M_\star)$. Each plane uses the same galaxies as the corresponding partial rank test. A stellar-mass-only relation is refitted to those same galaxies to measure the change in scatter when the additional variable is included. The scatter is defined as half the difference between the 84th and 16th percentiles of the vertical residuals in $\log_{10}j_\star$.

The best-fitting coefficients and scatters are listed in Table~\ref{tab:stellar_planes}. The $B/T$ coefficient is negative at all four redshifts, in agreement with the partial rank correlations. At fixed stellar mass, higher bulge fractions are associated with lower stellar specific angular momenta. Including $B/T$ reduces the scatter by 22, 21, 32 and 44 per cent at $z=0$, 0.5, 1 and 2, respectively. Including either gas fraction changes the scatter by less than 0.003 dex at every redshift in the corresponding matched sample. At $z=2$ the gas-fraction fits are based on 19 galaxies for H\,{\sc i} and 29 for total gas.\par
}

\section{Discussion}
\label{sec:discussion}

Taken together, the results reveal a clear contrast in the evolution of the different mass components. The \jmstar\ relation is already established by $z=2$ and subsequently evolves in a relatively smooth manner, whereas the gaseous relations undergo much stronger changes, particularly between $z=0.5$ and the present day. {The H\,{\sc i} associated with the selected galactic gas has a shallow $j$--$M$ slope at high redshift and a slope close to the stellar value at $z=0$. The total-gas relation also develops a steeper present-day slope.} The dark matter relation evolves in the opposite direction, becoming progressively shallower towards low redshift and approaching the canonical $\alpha\simeq2/3$ behaviour by the present day. {The similarity of the stellar and selected H\,{\sc i} slopes emerges at late times in these samples. The extent to which the relation for the full H\,{\sc i} disc evolves in the same way depends on the contribution of diffuse gas at each epoch. Synthetic 21-cm observations of SIMBA reproduce the observed H\,{\sc i} size--mass relation to within about 0.1 dex \citep{hank2025}. This tests the spatial extent of the atomic gas, while the angular-momentum relation also depends on its kinematics.} More generally, the contrasting evolution of the stellar, total-gas, and H\,{\sc i} relations indicates that the angular-momentum distributions of the different baryonic components do not evolve in parallel, despite being measured within the same galaxies.

{The steepening means that the late-time change in fitted specific angular momentum is more positive at higher gas masses. One possible explanation is that the accumulation or retention of gas at large radii becomes more important in systems with larger gas reservoirs, since that material contributes strongly to the angular momentum. The H\,{\sc i} relation is also sensitive to how shielding and the partition between atomic and molecular hydrogen affect the radial distribution of H\,{\sc i} within galaxies. The stellar relation can evolve more gradually because it reflects stars formed at different epochs. Changes in the gas reservoir affect the stellar component through processes such as subsequent star formation and gravitational torques \citep[e.g.][]{lagos2017}. The relative contributions of these processes, the gas prescription and changes in the selected galaxy population remain uncertain.}

The residual analysis adds a complementary galaxy-by-galaxy view. The stellar--total-gas residuals show little correspondence at $z=0$ and $z=0.5$, become clearly related at $z=1$, and are strongly coupled at $z=2$. Galaxies with unusually high or low stellar angular momentum at fixed stellar mass therefore tend at the higher-redshift epochs to have correspondingly high or low total-gas angular momentum at fixed gas mass. Yet the partial-rank analysis shows that the \emph{amount} of total gas is only weakly related to $j_\star$ at fixed $M_\star$. These two results are not contradictory: they indicate that gas content and gas angular-momentum state contain different information. A galaxy can have an ordinary gas fraction for its stellar mass while the angular momentum carried by that gas is unusually high or low. The high-redshift coupling therefore appears to concern the dynamical state of the gaseous reservoir rather than simply how much gas is present. The weak stellar--dark matter residual correlations at all epochs likewise argue against a simple one-to-one mapping between the instantaneous positions of galaxies and their haloes within their respective \jm\ relations.

The strong $B/T$ result points instead to internal stellar structure as the most persistent correlate of stellar angular momentum at fixed stellar mass. This is consistent with the established connection between angular momentum and morphology, S\'ersic index, bulge fraction, and stellar concentration. The progressive strengthening of the $j_\star$--$B/T$ partial correlation towards high redshift should not by itself be interpreted as establishing a particular causal sequence: both angular momentum and bulge growth may respond to mergers, disc instabilities, star formation, and the angular momentum of newly accreted material. Nevertheless, the fact that the anticorrelation remains strong after controlling for stellar mass, and is present in every redshift sample considered, {indicates that the connection between stellar angular momentum and internal structure is more robust in these selected SIMBA galaxies than the corresponding connection with gas fractions derived from the galaxy gas lists.}

\section{Conclusions}
\label{sec:conclusions}

The SIMBA m25n512--s50 simulation is used to compare the specific angular momentum of stellar, total-gas, H\,{\sc i}, and dark matter components from $z=0$ to $z=2$, applying the same component-specific centre-of-mass--peak-density selection at every epoch. {At $z=0$, selecting the H\,{\sc i} carried by dense gas assigned to galaxies yields a \jm\ slope of 0.512, close to the stellar slope of 0.532.} {Resolved 21-cm observations typically also trace diffuse H\,{\sc i} in the outer disc. This gas can contribute substantially to the specific angular momentum because of its large galactocentric radius, which limits direct comparison of the observed slope with that of the dense gas selected here.} {The total-gas relation is steeper and more dispersed, and the dark matter slope is close to $2/3$.} The stellar relation is already well defined at $z=2$ and becomes progressively steeper and tighter towards low redshift. {For the selected galactic gas, the largest changes in the total-gas and H\,{\sc i} relations occur between $z=0.5$ and $z=0$. The dark matter relation becomes progressively shallower towards the present day.}

The galaxy-by-galaxy comparisons show little correspondence between the stellar and total-gas angular-momentum residuals at $z=0$ and $z=0.5$, a clear relation at $z=1$, and strong coupling at $z=2$. H\,{\sc i} provides weaker evidence for the same pattern, while stellar--dark matter residual correlations remain weak throughout. {Partial Spearman tests controlling for stellar mass show that H\,{\sc i} and total-gas fractions measured from the selected galactic gas are weak correlates of $j_\star$ across the snapshots.} Stellar structure is very different: $j_\star$ anticorrelates strongly with $B/T$ at every epoch, and the partial correlation strengthens from $-0.371$ at $z=0$ to $-0.728$ at $z=2$. The combined results therefore distinguish three aspects of galaxy evolution that need not track one another: the amount of gas present, the angular momentum carried by that gas, and the internal stellar structure. In SIMBA, the latter two show much stronger connections to stellar angular momentum than gas fraction alone.

\section*{Acknowledgements}

The author thanks the anonymous referee for useful comments and constructive criticism that improved the quality of the paper.  The author acknowledges the use of the SIMBA simulation data and associated analysis products and the use of the ilifu cloud computing facility – www.ilifu.ac.za, a partnership between the University of Cape Town, the University of the Western Cape, Stellenbosch University, Sol Plaatje University and the Cape Peninsula University of Technology. The ilifu facility is supported by contributions from the Inter-University Institute for Data Intensive Astronomy (IDIA – a partnership between the University of Cape Town, the University of Pretoria and the University of the Western Cape), the Computational Biology division at UCT and the Data Intensive Research Initiative of South Africa (DIRISA).
\section*{Data Availability}

The SIMBA simulation data analysed in this work are described by \citet{Dave2019}. The derived measurements and analysis products underlying the results presented in this article will be shared on reasonable request to the corresponding author.

\bibliographystyle{mnras}
\bibliography{bibliography}



\bsp
\label{lastpage}
\end{document}